\pdfoutput=1
\documentclass[preprint,12pt,authoryear]{elsarticle}

\usepackage[T1]{fontenc}
\usepackage[utf8]{inputenc}
\usepackage{amsmath,amssymb,bm}
\usepackage{graphicx}
\usepackage{booktabs}
\usepackage{multirow}
\usepackage{array}
\usepackage{tabularx}
\usepackage{microtype}
\usepackage{xurl}
\usepackage{hyperref}
\usepackage[nameinlink,noabbrev]{cleveref}
\hypersetup{colorlinks=true,allcolors=blue,breaklinks=true}
\graphicspath{{figures/}}

\makeatletter
\def\ps@pprintTitle{%
  \let\@oddhead\@empty
  \let\@evenhead\@empty
  \def\@oddfoot{\hfil\footnotesize\itshape Preprint\hfil}%
  \let\@evenfoot\@oddfoot}
\makeatother

\newcommand{\AION}{\textsc{AION-1}}
\newcommand{\GZ}{\textsc{Galaxy Zoo: 3D}}

\newcommand{\RL}{Richardson--Lucy}
\newcommand{\PSNR}{\mathrm{PSNR}}
\newcommand{\SSIM}{\mathrm{SSIM}}

\begin{document}
\begin{frontmatter}

\title{AION-1 Sensitivity and Score-Based Diffusion in Inverse Imaging}

\author[inst1]{Rajit Shrivastava\corref{cor1}}
\cortext[cor1]{Corresponding author.}
\ead{rajit.17shri1@gmail.com}
\affiliation[inst1]{organization={Independent Researcher},country={India}}

\begin{abstract}
A restored galaxy image may match its reference closely and still have lost a feature that astronomers care about. I look at this problem through two separate experiments. Track A applies a known Gaussian-blur and two-fold-decimation transform to 50 four-band Legacy Survey DR10 cutouts, then restores them with a generalized Richardson--Lucy (RL) routine and measures a frozen AION-1 representation. As blur width increases from 0.75 to 4.0 pixels, mean AION cosine similarity decreases from 0.9604 to 0.9165. With the matched synthetic operator, 20 RL iterations increase mean PSNR from 30.94 to 43.52 dB (moderate), 27.98 to 38.57 dB (strong), and 24.83 to 32.18 dB (very strong). Because the arrays are linearly interpolated after decimation, these values describe the combined perturbation; mask-derived bar metrics are omitted because scale provenance and WCS registration were not verified. Track B trains an NCSN++ model on 2,369 rendered 8-bit RGB images. It improves PSNR and SSIM for all 64 validation images under matched VP-SDE corruption. A separate heuristic blur-plus-Poisson-pseudo-count reconstruction reaches 33.92 dB PSNR and 0.9047 SSIM on 48 validation images, versus 30.24 dB and 0.8012 for a one-iteration RL baseline. The validation data were used during model development; RGB values are not calibrated linear flux, the pseudo-count process is not physical, the Tweedie initialization is mismatched, and high-frequency diagnostics show attenuation. We claim neither physical morphology recovery nor superiority over established restoration methods.
\end{abstract}

\end{frontmatter}

\section{Introduction}
Any image of the sky that reaches an astronomer has already been shaped by the telescope optics, the detector, the pixel grid it was sampled onto and whatever calibration pipeline processed it, which is why it should never be mistaken for a direct view of a noise-free object. The optics smear light into neighbouring pixels; sampling discards fine spatial information; photon-counting and detector noise bury faint structure \citep{bertero2009,dey2019}. Restoration methods attempt to undo some of this, but the inverse problem is ill-posed in the usual sense that many different latent images are compatible with one observation, and the classical iterative schemes that are still in everyday use (Richardson--Lucy above all) give answers that depend on the assumed forward model, on how the boundaries are handled, on whether positivity is enforced and on when one decides to stop \citep{richardson1972,lucy1974,starck1998}.

For galaxies, a high global pixel score does not guarantee that every scientifically relevant feature has survived. Bars, spiral arms, compact sources and low-surface-brightness outskirts live at different spatial scales. Human-labelled catalogues such as \GZ{} provide spatial labels for these features, but a regional metric only has a physical meaning once the label has been mapped correctly onto the image under test \citep{masters2021,calabretta2002}. Convolutional networks and other learned representations have been used for some time to organise galaxy morphology at scale \citep{dieleman2015,walmsley2022}, and astronomical foundation models now aim to offer reusable representations across surveys and data types.

Two recent developments prompted the work described here. One is \AION{}, a pretrained omnimodal foundation model for astronomical data whose image pathway was trained on, among other things, Legacy Survey imaging \citep{parker2025aion}. The other, from a quite different community, is the use of score-based diffusion models as priors for inverse imaging; these models can represent complicated image distributions, and when the likelihood and the prior are combined in a consistent way they have been shown to work well on deblurring-type problems \citep{song2021,feng2023,feng2024}. I wanted to know, first, whether distances in the embedding space of a model like AION-1 actually follow changes in galaxy structure, and second, whether a learned image prior trained on a modest galaxy sample could help with a controlled inverse problem without smoothing away the detail one is trying to recover.

The paper is organised around two experimental tracks that address these questions separately. In Track A I degrade Legacy Survey cutouts with a known transform, watch how frozen AION-1 embeddings respond, and then try to undo the degradation with a generalized \RL{} scheme. In Track B I train a small score model on RGB galaxy images and use it for denoising and for a blur-plus-Poisson-pseudo-count reconstruction heuristic. The two tracks share a concern with image fidelity but nothing else: they use different image representations, different data and different evaluation protocols, and they were never joined into a single pipeline. Results from the two tracks are therefore not directly comparable and should not be read as an integrated method \citep{parker2025aion,song2021,feng2023}.

This is an exploratory study whose contribution is a set of controlled numerical experiments and image-level diagnostics, with the implemented operators, metric definitions and data splits stated explicitly. In this version, only global image metrics and the defined AION representation comparisons are reported for Track A. Mask-derived bar-region measurements are omitted because the scale provenance and WCS registration of the downloaded segmentation arrays could not be established. Neither an embedding change nor an image-level proxy is interpreted as evidence that a physical bar has been recovered.

\section{Related work}
\subsection{Astronomical representations and morphology}
AION-1 handles heterogeneous astronomical inputs by tokenizing each modality separately and feeding the tokens to a transformer \citep{parker2025aion}. Throughout this paper the model is frozen; it is not fine-tuned. When the embedding of a degraded cutout differs from that of the original, the immediate conclusion is that the model's internal representation has changed, not that a physical morphological quantity has changed by a corresponding amount. More generally, learned image features depend on the labels, dataset construction and task definition used to interpret them \citep{dieleman2015,walmsley2022}. The flattened-token comparison used here is therefore treated as a representation-sensitivity diagnostic, not as a measurement of bar survival.

\subsection{Survey images and morphology catalogues}
The DESI Legacy Imaging Surveys supply wide-area optical images and catalogues \citep{dey2019}. \GZ{} provides crowd-sourced maps of galaxy centres, bars, spiral arms and foreground stars for MaNGA targets \citep{masters2021}. WCS conventions define the transformation between image pixels and sky coordinates \citep{calabretta2002}. A scalar pixel-scale conversion and array centring do not substitute for reprojection between celestial coordinate grids. Because the provenance and WCS alignment of the segmentation arrays used in the original workflow could not be verified, those masks are not used as spatial evaluation targets in the present version.

\subsection{Restoration, score models, and image metrics}
The multiplicative \RL{} algorithm is a standard tool for astronomical deconvolution \citep{richardson1972,lucy1974,starck1998,bertero2009}. Its behaviour depends on the assumed forward operator, boundary handling and stopping rule; over-iteration can amplify noise rather than improve every image metric \citep{starck1998,bertero2009}. Score-based diffusion models learn gradients of progressively corrupted data distributions \citep{song2021}. Feng et al. formulate score-based models as priors within posterior inverse-imaging methods, including deblurring, and later develop an efficient surrogate prior for variational Bayesian imaging \citep{feng2023,feng2024}. The Track B procedure tested here is a heuristic and does not implement either of those posterior methods.

PSNR and structural similarity (SSIM) are two reference-based image scores that complement each other. PSNR follows from mean squared error for a given dynamic range, while SSIM compares local luminance, contrast and structure \citep{wang2004}. Both are computed with scikit-image \citep{vanderwalt2014}, and neither, of course, measures whether an image is astrophysically right. Two statistical points also matter for what follows. Bootstrap intervals \citep{efron1979} tell us about sampling variation and nothing more; they do not undo data leakage or the bias introduced when a parameter is chosen on the data it is later evaluated on. 

\section{Data and experimental design}
\subsection{Track A: four-band Legacy Survey cutouts}
The Track A sample consists of 50 cutouts selected without replacement, using pandas \texttt{DataFrame.sample} with \texttt{random\_state=42}, from 866 candidates that passed the notebook's eligibility filter. The final sample was not ranked by brightness, bar-vote fraction or cutout size. Because the eligibility criteria favour objects with higher bar-vote counts and positive pixels in the distributed bar channel, the sample is not representative of all galaxies. Each cutout has four bands ($g,r,i,z$) of $160\times160$ pixels at a nominal scale of 0.262 arcsec pixel$^{-1}$. The inputs are survey flux maps from the Legacy Survey DR10 cutout service \citep{dey2019}; they are reference images for the controlled experiment, not noise-free images of the underlying galaxies.

The original candidate-selection workflow used the distributed \GZ{} bar-vote and segmentation information to define an eligible pool: at least 20 bar votes, at least 100 positive pixels in the distributed bar channel, and finite right ascension and declination. The 50 cutouts were then sampled without replacement from the 866 eligible records. The notebook subsequently rescaled and centred the downloaded segmentation array, but the dataset documentation describes the distributed $96\times96$ segmentation arrays as already resampled to the nominal Legacy Survey scale and centre-cropped. The original analysis may therefore have applied a second pixel-scale conversion, and it did not reproject the source mask through the source and cutout WCS solutions. For this version, the segmentation arrays are reported only as part of the historical candidate-selection procedure; they are not used to compute regional metrics, to assess bar recovery, or to support a morphology claim. A quantitative mask analysis is deferred until the original GZ3D FITS masks can be checked and reprojected to the Legacy Survey cutout WCS \citep{calabretta2002,masters2021}. The replication dataset documentation is linked in Sec.~3.2.

\subsection{Track B: RGB score-prior dataset}
The Track B images were drawn from the \texttt{train} split of the public \texttt{astronolan/gz3d-aion-replication-attempt} dataset (2,839 RGB galaxy records; \url{https://huggingface.co/datasets/astronolan/gz3d-aion-replication-attempt}). Fifty identifiers reserved for the separate Track A sample were excluded, leaving 2,789 candidates for Track B. These candidates were divided with random seed 42 and an 85:15 training--validation fraction, stratified by four bins of GZ:3D bar-vote count: 0--4 votes (515 training, 91 validation), 5--11 (676, 120), 12--22 (595, 105), and at least 23 (583, 104). The resulting arrays contain 2,369 training and 420 validation images. Bar votes were used only for stratification; they were neither input features nor prediction targets. Each $96\times96$ RGB raster was downsampled to $64\times64$ with OpenCV area interpolation, stored as an unsigned 8-bit array, and divided by 255 when loaded. The resulting values are normalized RGB code values, not calibrated, band-resolved linear flux measurements. The supplied dataset documentation and arrays do not specify an inverse display-transfer function or provide calibrated linear flux for these RGB images; division by 255 therefore rescales the 8-bit code values to $[0,1]$ but does not recover a physical flux scale. The 420-image validation array was used for checkpoint assessment and subsequent parameter selection; the later 64-image denoising and 48-image reconstruction evaluations were subsets of that same validation array. No independent Track B test split was used, so these evaluations are not independent of model development.

For the score model I adapted the public code released with the work of Feng and collaborators \citep{feng2023,feng2024}; the underlying VP-SDE formulation follows score-based generative modelling through stochastic differential equations \citep{song2021}. It is an NCSN++ network with a variance-preserving stochastic differential equation (VP-SDE), 1,000 discrete noise levels, $\beta_{\min}=0.1$, $\beta_{\max}=10.0$, batch size 32, an Adam optimiser with learning rate $2\times10^{-4}$, and an exponential moving average of the parameters for evaluation. Training resumed from a step-2,000 checkpoint and ran to step 5,000. The 20,000-step value in the configuration is a planned maximum and not the training length reported here.

On the fixed set of 13 available validation batches, the later audit gives mean validation losses of 65.38, 58.20, 61.49 and 55.79 at steps 2,000, 2,700, 3,000 and 5,000. The trend is not monotonic, and the intensity statistics of sampled images also vary between checkpoints. A limited terminal-prior sampling diagnostic was performed for the step-2,000 checkpoint, but it used a global scalar-Gaussian approximation to the terminal distribution and does not preserve the spatial covariance or morphology of the true terminal distribution. It is therefore not a comprehensive assessment of unconditional galaxy generation. All denoising and inverse-imaging tests below use the step-5,000 checkpoint, which has the lowest of the four reported validation losses; no claim of well-calibrated unconditional generation is made.

\begin{table}[!htbp]
\centering\small
\caption{Data summary. The two tracks use different inputs and are evaluated separately.}
\label{tab:data}
\begin{tabularx}{\linewidth}{>{\raggedright\arraybackslash}p{0.22\linewidth}>{\raggedright\arraybackslash}X>{\raggedright\arraybackslash}X}
\toprule
 & \textbf{Track A} & \textbf{Track B} \\
\midrule
Input & Four-band Legacy Survey DR10 FITS cutouts & RGB replication-dataset images \\
Tensor shape & $4\times160\times160$ & $64\times64\times3$ after resizing \\
Sample & 50 selected objects from 866 eligible candidates & 2,839 source records; 50 excluded; 2,369 train and 420 validation \\
Model use & Frozen AION-1; synthetic degradation and RL restoration & NCSN++ score model; VP-SDE denoising and synthetic inverse-imaging test \\
Critical caveat & Mask-derived metrics excluded pending scale/WCS verification & No independent test split; evaluation subsets come from the development validation array \\
\bottomrule
\end{tabularx}
\end{table}

\section{Methods}
\subsection{Track A: controlled blur and resampling}
For a reference image $x_b$ in band $b$, the synthetic low-resolution observation is
\begin{equation}
 y_{\sigma,b}=D_2(G_\sigma * x_b),
 \label{eq:trackA_forward}
\end{equation}
where $G_\sigma$ is a Gaussian filter and $D_2$ keeps every second row and column. I use $\sigma\in\{0.75,1.5,2.5,4.0\}$ pixels. Decimation leaves an $80\times80$ array, which is linearly interpolated back to $160\times160$ before display, pixel-metric computation and AION-1 encoding. The forward operator in Eq.~\eqref{eq:trackA_forward} ends at the $80\times80$ array; the subsequent interpolation is a separate post-processing operation used to compare arrays at the reference size. Linear interpolation itself acts as a spatial smoothing kernel, so the reported degraded-image PSNR, SSIM and AION measurements include both the sampling loss and the interpolation response, in addition to the Gaussian blur. No decimation-and-interpolation-only ($\sigma=0$ with $D_2$ still applied) control was run. Consequently, these measurements quantify the combined blur--decimation--upsampling perturbation and do not isolate the effect of the Gaussian PSF or the interpolation kernel.

\begin{figure}[!htbp]
  \centering
  \includegraphics[width=\textwidth, height=\textheight, keepaspectratio]{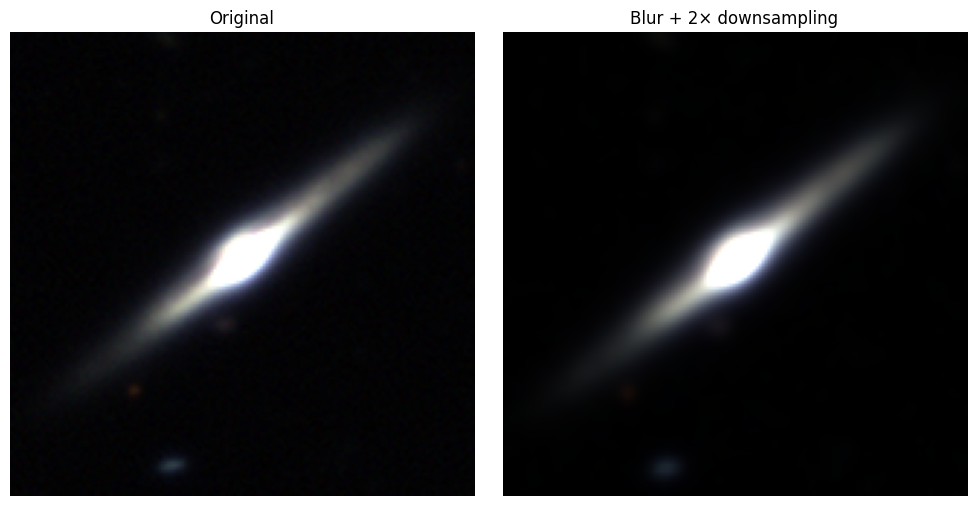}
  \caption{A Track A cutout before and after the primary degradation, which here means Gaussian filtering followed by decimation by two and linear interpolation back to the original array size.}
  \label{fig:degradation}
\end{figure}

\subsection{AION-1 representation similarity}
The frozen AION-1 checkpoint returns 576 tokens with 768 features per token for each four-band cutout. In the analysis performed here, the final token-by-feature array is flattened in its existing token order into a vector of 442,368 scalar coordinates. This is a coordinate-wise comparison of the final token representations: it retains token ordering, assigns equal weight to every token--feature coordinate, and applies no separate token pooling or spatial weighting at comparison time. Consequently, the score is not invariant to a permutation of the token sequence: changing token positions while preserving the set of token vectors can change the flattened cosine and Euclidean distance. Nor is this comparison a spatially shift-equivariant measure, and it does not identify which image region caused a representation change. The encoder's internal attention has already operated before this representation is returned; the limitation is in the post-encoding summary used here, not an absence of attention within AION-1. Mean-pooled token representations, per-token similarity maps, and any architecture-defined global or CLS representation were not evaluated. The present metrics should therefore be interpreted as sensitivity of the ordered flattened final-token tensor, not as a uniquely defined global semantic embedding or a spatially localized morphology diagnostic. Writing $z(x_i)$ for the flattened vector of the original cutout and $z(\tilde y_{\sigma,i})$ for that of its degraded counterpart, the two quantities I track are the cosine similarity and the Euclidean distance,
\begin{align}
 c_i(\sigma)&=\frac{z(x_i)^\top z(\tilde y_{\sigma,i})}{\|z(x_i)\|_2\,\|z(\tilde y_{\sigma,i})\|_2},\label{eq:cosine}\\
 d_i(\sigma)&=\|z(x_i)-z(\tilde y_{\sigma,i})\|_2.\label{eq:l2}
\end{align}
where a cosine close to one means that the degraded cutout lands in nearly the same direction of embedding space as the original. The Euclidean distance is computed between the flattened $442{,}368$-element vectors and is reported in the model's unnormalised embedding scale; it is not a calibrated physical unit. For the four-band pixel metrics, each galaxy's PSNR and SSIM are the unweighted means of the four band-specific values defined below. I have not calibrated either embedding quantity against a physical morphology parameter, and therefore use them only to gauge representation sensitivity, not as estimates of bar fidelity \citep{parker2025aion}.

\subsection{Track A: generalized Richardson--Lucy update}
The low-resolution observation is the data supplied to the reconstruction. The forward operator is
\begin{equation}
 A_\sigma(x)=D_2(H_\sigma x)=D_2(G_\sigma*x),
 \label{eq:forwardA}
\end{equation}
where $H_\sigma$ denotes Gaussian filtering with SciPy's reflective boundary convention and $D_2$ selects every second row and column. The initial $160\times160$ estimate is obtained by linear interpolation of the observed $80\times80$ array. The exact adjoint of this sampled operator is $A_\sigma^*=H_\sigma^*D_2^\top$. For the symmetric Gaussian filter used here, $H_\sigma^*=H_\sigma$, and $D_2^\top$ is implemented by inserting the observed values at every second pixel of a zero-filled array:
\begin{equation}
 A_\sigma^*(u)=H_\sigma^*D_2^\top u=G_\sigma*Z_2(u).
 \label{eq:adjointA}
\end{equation}
No factor of four is required in $D_2^\top$: the forward operation selects samples rather than averaging each $2\times2$ block, and the multiplicative update includes the normalising denominator $A_\sigma^*\mathbf{1}$. A numerical dot-product test using the same reflective Gaussian filter and zero-insertion implementation was carried out for all four tested widths. The largest relative discrepancy in $\langle A_\sigma x,u\rangle=\langle x,A_\sigma^*u\rangle$ was $4.41\times10^{-7}$, supporting the adjoint identity to single-precision numerical tolerance. The PSF kernel is normalised by the filtering operator. This check verifies operator consistency for the synthetic model; it does not validate the model as a realistic telescope PSF.

The multiplicative update I implement is
\begin{equation}
 x^{(k+1)}=\max\!\left\{0,\;x^{(k)}\odot
 \frac{A_\sigma^*\!\left[y_\sigma\oslash(A_\sigma x^{(k)}+\epsilon)\right]}
 {A_\sigma^*\mathbf{1}+\epsilon}\right\},
 \label{eq:rlA}
\end{equation}
where $\odot$ and $\oslash$ are elementwise multiplication and division and $\epsilon=10^{-8}$. The main reconstruction, the PSF-mismatch test and the noise stress tests all use 20 iterations unless an iteration-sensitivity experiment is explicitly described. The reconstruction loop was configured for the moderate ($\sigma=1.5$), strong ($\sigma=2.5$) and very-strong ($\sigma=4.0$) levels; the mild level ($\sigma=0.75$) was included in the forward-degradation sensitivity sweep but was not included in the reconstruction loop. The notebook records no technical exclusion criterion for the mild level, so this is a coverage omission rather than a result-based exclusion; no conclusion about RL recovery at the mild level is drawn. The survey cutouts are flux maps and can contain negative background-subtracted values, so enforcing non-negativity in Eq.~\eqref{eq:rlA} is not a full likelihood for the underlying DR10 data. The experiment is a matched synthetic stress test, not a realistic Poisson model for DR10.

\subsection{Track A global image metrics}
For each band, PSNR uses the reference-image range $R=P_{99.5}(x)-P_{0.5}(x)$:
\begin{equation}
 \PSNR(x,\hat x)=10\log_{10}\frac{R^2}{\operatorname{MSE}(x,\hat x)}.
\end{equation}
For each galaxy, PSNR and global SSIM are first calculated separately in each of the $B=4$ bands and then combined by the unweighted arithmetic mean. For band $b$, the peak signal-to-noise ratio uses $R_{ib}=P_{99.5}(x_{ib})-P_{0.5}(x_{ib})$ as the data range:
\begin{equation}
 \PSNR_{ib}=10\log_{10}\frac{R_{ib}^{2}}{\operatorname{MSE}(x_{ib},\hat x_{ib})},\qquad
 \overline{\PSNR}_{i}=\frac{1}{B}\sum_{b=1}^{B}\PSNR_{ib}.
\end{equation}
Global SSIM is likewise averaged over the four bands, with a seven-pixel window, the same percentile-derived data range, and the standard luminance, contrast and structure formulation \citep{wang2004}. The implementation uses scikit-image \citep{vanderwalt2014}. No mask-weighted or bar-crop metric is reported in this version because the downloaded segmentation arrays could not be verified as WCS-registered evaluation masks.

\subsection{Track B: VP-SDE-matched denoising}
The VP-SDE forward marginal is
\begin{equation}
 x_t=\alpha(t)x_0+\sigma(t)\varepsilon,\qquad \varepsilon\sim\mathcal N(0,I),
 \label{eq:vpsde}
\end{equation}
where $x_0$ is a clean RGB image normalised to $[0,1]$, $\varepsilon$ is standard Gaussian noise, and $\alpha(t)$ and $\sigma(t)$ are the mean and standard-deviation coefficients of the configured VP-SDE marginal \citep{song2021}. The 64 validation images were selected with a fixed random seed. For each $t\in\{0.02,0.05,0.10\}$, the sweep cell samples $x_t=\alpha(t)x_0+\sigma(t)\varepsilon$ using the JAX key $20261017+\operatorname{round}(1000t)$; it does not clip $x_t$ before score evaluation. It then forms the Tweedie-style estimate $\hat x_0=[x_t+\sigma(t)^2s_\theta(x_t,t)]/\alpha(t)$ and clips only the estimate to $[0,1]$ \citep{efron2011}. This experiment matches the model's Gaussian VP-SDE corruption and is a denoising test, not a spatial deblurring test. The notebook also contains a separate $t=0.05$ run using JAX key 20261017 rather than the sweep cell's key 20261067. Both cells use the session-loaded step-5,000 checkpoint, but the different keys generate different Gaussian noise realizations and therefore slightly different aggregate metrics. Table~\ref{tab:denoise} consistently reports the sweep-cell realization (key 20261067); the alternate result is not a second estimate of the same noisy inputs.

\subsection{Track B: synthetic blur-plus-Poisson-pseudo-count experiment}
I blur 64 normalised $64\times64$ RGB validation images with a Gaussian PSF of $\sigma=1.5$ pixels, using reflective boundaries. These inputs are 8-bit rendered RGB code values divided by 255, not calibrated linear flux maps or detector counts. The upstream RGB transfer/display function is not documented in the supplied dataset, so the normalization does not establish a linear relation between pixel values and incident photons. For a controlled numerical experiment, the blurred values are clipped to $[0,1]$ and used as Poisson means with a nominal pseudo-count scale $s=1000$. This produces a mathematically defined Poisson perturbation of rendered RGB intensities, but it is not a calibrated astronomical photon-counting or detector-noise model:
\begin{equation}
 k\sim\operatorname{Poisson}\!\left(s\max(Ax,0)\right),\qquad y=k/s,
 \label{eq:poisson}
\end{equation}
where $A$ is the spatially invariant Gaussian blur operator. The random seed for the updated benchmark is 20261018. The operator is stored as a matrix so that forward and adjoint calculations are explicit. The relative adjoint error is $1.87\times10^{-6}$, the maximum forward-comparison error is $2.38\times10^{-7}$, and the maximum difference from an independent SciPy filtering calculation is $1.79\times10^{-7}$. These checks show that the synthetic operator is internally consistent. They do not show that it models any particular telescope PSF.

The score prior enters first through the Tweedie-style initialization
\begin{equation}
 \hat x_0^{\mathrm{init}}=\operatorname{clip}_{[0,1]}
 \left[\frac{y+\sigma(t)^2s_\theta(y,t)}{\alpha(t)}\right].
 \label{eq:tweedie}
\end{equation}
Here the blurred, Poisson-corrupted observation $y$ is passed straight into a formula that was derived for the VP-SDE corruption of Eq.~\eqref{eq:vpsde}. The two do not match: our observation went through a spatial operator and a Poisson sampling process. The initialization is thus a heuristic and not a principled score-based posterior estimate for Eq.~\eqref{eq:poisson} \citep{efron2011,feng2023,feng2024}.

Three approximate data-consistency steps follow. I use $t=0.005$, nominal step size $\eta=3\times10^{-4}$ and three updates, chosen on the first 16 images from $t\in\{0.001,0.003,0.005,0.01\}$ and $\eta\in\{10^{-4},3\times10^{-4},10^{-3}\}$. The Poisson negative log-likelihood gradient for counts $k\sim\mathrm{Poisson}(sA(x))$ is
\begin{equation}
 g_{\mathrm{Pois}}(x)=sA^\top\mathbf{1}
 -A^\top\!\left[\frac{k}{A(x)+\epsilon}\right].
 \label{eq:dc_grad}
\end{equation}
Writing the count-normalised observation as $y=k/s$, this becomes
$g_{\mathrm{Pois}}(x)=s\,\widetilde g(x)$, where
\begin{equation}
\begin{aligned}
 \widetilde g(x)
 &=A^\top\!\left[\mathbf{1}
 -\frac{y}{A(x)+\epsilon}\right],\\
 x^{(j+1)}
 &=\operatorname{clip}_{[0,1]}\left[
 x^{(j)}-\eta_{\mathrm{eff}}
 \frac{\widetilde g(x^{(j)})}{A^\top\mathbf{1}+\epsilon}\right],\\
 \eta_{\mathrm{eff}}&=s\eta=0.3.
\end{aligned}
\label{eq:dc}
\end{equation}
The normalization by $A^\top\mathbf{1}+\epsilon$ is elementwise. Thus the step used in the reported run is not a $3\times10^{-4}$-scale perturbation after count normalisation: its effective step is $0.3$. The effective step scales with the pseudo-count scale $s$; if $s$ changes, $\eta$ must be adjusted inversely to preserve $\eta_{\mathrm{eff}}$, or the step must be retuned. This tuning is specific to $s=1000$ and the stated synthetic pseudo-count experiment. Because the input is rendered RGB rather than calibrated linear flux, the Poisson likelihood serves only as a synthetic corruption model and should not be interpreted as representing real astronomical photon statistics. The saved final benchmark records aggregate metrics for the complete pipeline but does not record PSNR and SSIM for $\hat x_0^{\mathrm{init}}$ before the three updates. Its contribution therefore cannot be separated from the contribution of the data-consistency steps in this analysis, and the reported gain must not be interpreted as evidence that three likelihood-gradient steps independently invert the blur. The initialization also violates the distributional assumptions of the Tweedie expression because $y$ has undergone spatial blur and Poisson sampling rather than the VP-SDE corruption in Eq.~\eqref{eq:vpsde}. A principled successor would incorporate the forward operator into score-based posterior sampling or likelihood guidance \citep{efron2011,feng2023,feng2024}.

\subsection{Track B baselines and morphology diagnostics}
I tune the generalised RL iteration count by PSNR on the first 16 images, testing 1, 2, 3, 5, 8, 10, 15, 20 and 30 iterations. For each RGB channel, the forward matrix is $A(U)=GUG^\top$, where $G$ is constructed from a one-dimensional Gaussian-filter matrix with $\sigma=1.5$, reflective boundaries and truncation at four standard deviations; the implemented adjoint is $A^\top(U)=G^\top U G$. The initial estimate is $x^{(0)}=\max(y,10^{-8})$, and the multiplicative update is
\begin{equation}
 x^{(k+1)}=x^{(k)}\odot
 \frac{A^\top\!\left[y\oslash(Ax^{(k)}+\epsilon)\right]}
 {A^\top\mathbf{1}+\epsilon},
 \qquad \epsilon=10^{-10}.
 \label{eq:rlB}
\end{equation}
The iterations use reflective boundaries through the matrix $G$; no clipping to $[0,1]$ is applied inside the iteration, although the final estimates are clipped to $[0,1]$ when the image metrics are evaluated. The selected baseline uses one iteration. In this unregularised, noisy synthetic problem, later iterations can fit increasingly fine-scale fluctuations and reduce PSNR/SSIM against the clean target; the observed decline is consistent with the need for early stopping, but it is not by itself proof of a specific noise-fitting mechanism. The other 48 images are excluded from that sweep, but all 64 images come from the validation array that was used while developing the model and choosing checkpoints. The 48 images are thus held out from this per-image iteration tuning but are not independent of model development.

Before the morphology audit, each prediction and reference RGB image is clipped channelwise to $[0,1]$; grayscale intensity is then the unweighted mean of the three clipped channels. All diagnostics below are computed from these clipped grayscale arrays unless stated otherwise. For any reported ratio $r_i$, a complementary per-image deviation from unity is $|r_i-1|$. The saved notebook prints the signed ratio means but does not print the corresponding sample mean absolute deviations, so those values cannot be recovered from the reported aggregates alone.
\begin{enumerate}
\item \textbf{Flux ratio:} total positive reconstructed intensity divided by total positive reference intensity.
\item \textbf{Centroid shift:} Euclidean distance in pixels between positive-intensity weighted centroids.
\item \textbf{Ellipticity error:} absolute difference between $e=1-\sqrt{\lambda_2/\lambda_1}$, where $\lambda_1\geq\lambda_2$ are the eigenvalues of the intensity-weighted central second-moment matrix, computed about each image's own positive-intensity centroid.
\item \textbf{Gradient-RMS ratio:} RMS gradient magnitude divided by that of the reference, where $\nabla I=(\partial_x I,\partial_y I)$ is estimated by NumPy's first-order finite differences and $\mathrm{RMS}(\nabla I)=\sqrt{N^{-1}\sum_p[(\partial_x I_p)^2+(\partial_y I_p)^2]}$.
\item \textbf{High-frequency RMS ratio:} RMS of $H(I)=I-G_2*I$ divided by the corresponding reference RMS, where $G_2$ is a Gaussian filter with $\sigma=2$ pixels and the same default reflective boundary convention.
\item \textbf{Radial-profile RMSE:} RMSE between the prediction and reference radial profiles, each formed from mean grayscale intensity in two-pixel-wide annuli. The annuli are centred on the reference image's positive-intensity-weighted centroid; their outer edge is set by the maximum pixel radius in the $64\times64$ image. The same reference-centred annular assignment is used for the prediction and reference profiles.
\end{enumerate}
All of these are image-level diagnostics. They describe generic image properties and are not calibrated measurements of bars or other physical morphological structures.

\section{Results: Track A}
\subsection{Sensitivity to blur and resampling}
Table~\ref{tab:degradation} lists the means over the 50 galaxies. PSNR, global SSIM and AION cosine similarity decline as the combined blur--decimation--interpolation perturbation becomes stronger, while the Euclidean embedding distance increases from 295.13 to 427.64. These values are unweighted means across objects; the saved Track A summary does not include standard deviations for every reported metric. Because no decimation-and-interpolation-only control was run, the effect of Gaussian width cannot be separated from the fixed effects of sampling and interpolation. No bar-region metric is reported because the segmentation masks were not verified as spatially registered evaluation targets \citep{parker2025aion,wang2004}.

\begin{table}[!htbp]
\centering\small
\caption{Track A mean metrics across 50 galaxies. The perturbation combines Gaussian blur, two-fold decimation and linear upsampling; the table reports only global image metrics and final-token representation comparisons.}
\label{tab:degradation}
\begin{tabular}{lrrrr}
\toprule
Level ($\sigma$) & PSNR (dB) & Global SSIM & AION cosine & AION L2 \\
\midrule
Mild (0.75) & 32.8026 & 0.9367 & 0.9604 & 295.1281 \\
Moderate (1.5) & 30.9416 & 0.9277 & 0.9499 & 332.1848 \\
Strong (2.5) & 27.9797 & 0.9162 & 0.9318 & 386.9638 \\
Very strong (4.0) & 24.8283 & 0.8994 & 0.9165 & 427.6378 \\
\bottomrule
\end{tabular}
\end{table}

\begin{figure}[!htbp]
  \centering
  \includegraphics[width=\textwidth, height=\textheight, keepaspectratio]{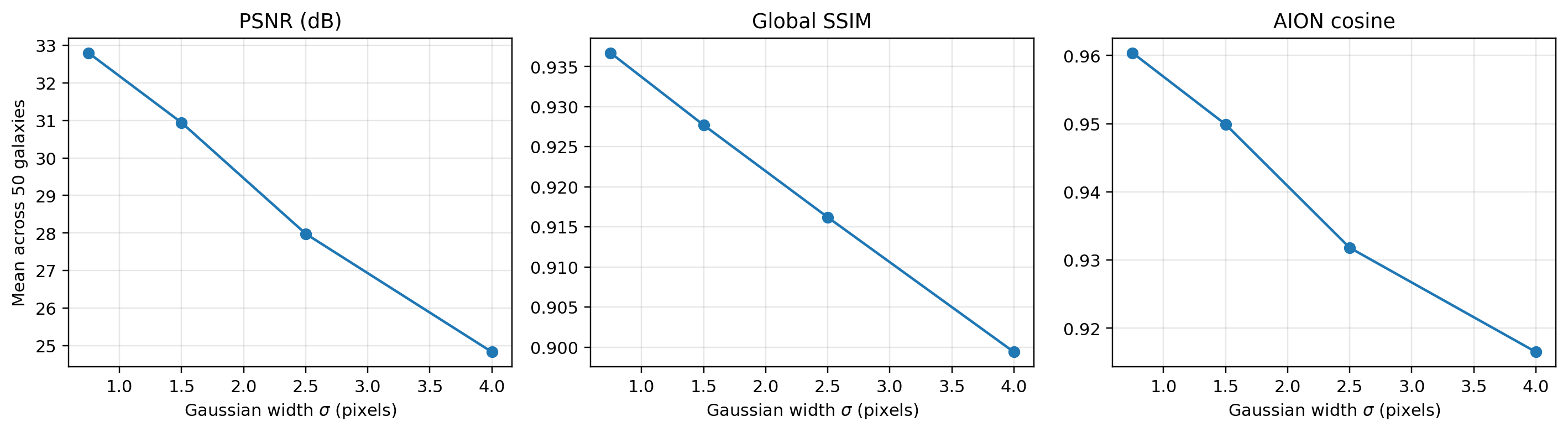}
  \caption{Aggregate response of global image metrics and the flattened AION-1 representation to the combined blur-and-resampling transform. No mask-derived bar-region metric is included.}
  \label{fig:trackA_trends}
\end{figure}

\subsection{Generalized RL reconstruction}
The main Track A reconstruction runs 20 iterations and assumes that the blur width used to degrade the image is known. Average global image metrics and AION cosine similarity against the original reference improve at the moderate, strong and very-strong levels. Table~\ref{tab:reconstructionA} reports PSNR, global SSIM and AION cosine; Table~\ref{tab:aion_l2_reconstruction} gives the corresponding Euclidean embedding distances. Each entry reads degraded $\rightarrow$ reconstructed.

\begin{table}[!htbp]
\centering\small
\caption{Track A global image metrics and AION cosine similarity before and after 20 generalised RL iterations, averaged over 50 galaxies.}
\label{tab:reconstructionA}
\begin{tabular}{lccc}
\toprule
Level & \shortstack{PSNR (dB)\\degraded $\to$ RL} & \shortstack{Global SSIM\\degraded $\to$ RL} & \shortstack{AION cosine\\degraded $\to$ RL} \\
\midrule
Moderate & 30.9416 $\to$ 43.5152 & 0.9277 $\to$ 0.9402 & 0.9499 $\to$ 0.9860 \\
Strong & 27.9797 $\to$ 38.5694 & 0.9162 $\to$ 0.9300 & 0.9318 $\to$ 0.9673 \\
Very strong & 24.8283 $\to$ 32.1779 & 0.8994 $\to$ 0.9194 & 0.9165 $\to$ 0.9433 \\
\bottomrule
\end{tabular}
\end{table}

\begin{table}[!htbp]
\centering\small
\caption{Track A AION embedding Euclidean distances before and after the 20-iteration restoration. Lower distance means the restored representation is closer to the original embedding.}
\label{tab:aion_l2_reconstruction}
\begin{tabular}{lrr}
\toprule
Degradation level & Degraded AION L2 & RL-reconstructed AION L2 \\
\midrule
Moderate ($\sigma=1.5$) & 332.1848 & 167.5755 \\
Strong ($\sigma=2.5$) & 386.9638 & 263.4874 \\
Very strong ($\sigma=4.0$) & 427.6378 & 351.4380 \\
\bottomrule
\end{tabular}
\end{table}

\begin{figure}[!htbp]
  \centering
  \includegraphics[width=\textwidth, height=\textheight, keepaspectratio]{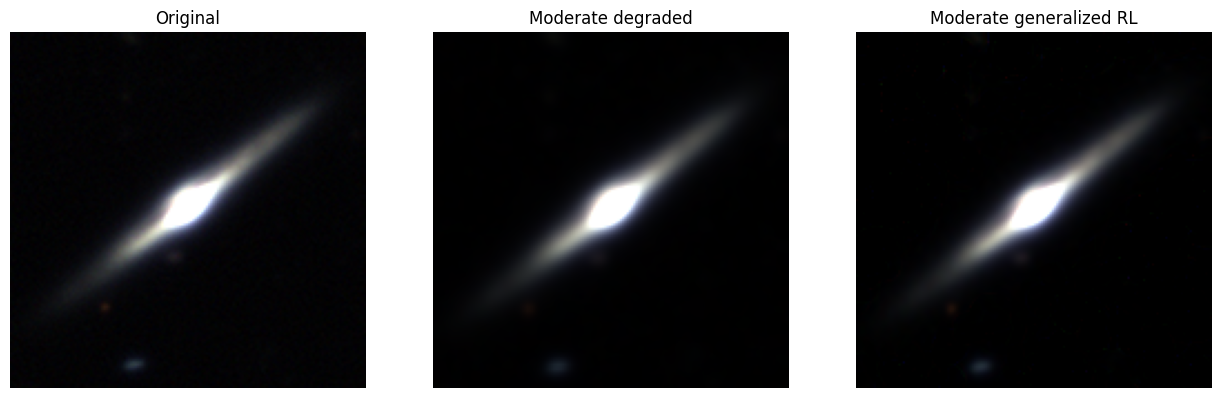}
  \caption{A single Track A galaxy: the original reference (left), the moderately degraded version (centre) and the output of 20 generalised RL iterations (right). One example cannot stand in for the sample-level metrics, but it provides a visual illustration of the global-image reconstruction experiment.}
  \label{fig:rl_example}
\end{figure}

What these numbers show is that a known synthetic transform can be largely undone when the reconstructor is handed the very operator that produced it. That is a much weaker statement than it may first appear. Nothing here tells us how the method would fare on a real observation, where the PSF is unknown and usually varies across the field, and the adjoint-pair test supports numerical consistency for the implemented reflective blur-and-decimation operator. This verification does not establish that the assumed synthetic transform is a realistic telescope model or that the non-negative multiplicative update is a statistically appropriate likelihood for background-subtracted survey fluxes.

\subsection{PSF mismatch, added noise, and iteration sensitivity}
Using a mismatched blur width reduces reconstruction quality. For data generated at $\sigma=2.5$ pixels, 20-iteration reconstructions with an assumed width of $\sigma=2.0$ or $\sigma=3.0$ have lower mean PSNR and AION cosine similarity than the matched reconstruction (Table~\ref{tab:psfmismatch}). Because only one PSF parameter was varied, this experiment provides a limited assessment of model mismatch.

\begin{table}[!htbp]
\centering\small
\caption{Effect of assuming the wrong PSF width in Track A. All data were generated with $\sigma=2.5$ pixels; each row is a 20-iteration RL run averaged over the 50 galaxies.}
\label{tab:psfmismatch}
\begin{tabular}{lrrr}
\toprule
Assumed $\sigma$ & PSNR (dB) & Global SSIM & AION cosine \\
\midrule
2.0 & 33.7677 & 0.9291 & 0.9644 \\
2.5 & 38.5694 & 0.9300 & 0.9673 \\
3.0 & 34.6607 & 0.9268 & 0.9589 \\
\bottomrule
\end{tabular}
\end{table}

For the Track A noise stress test (Table~\ref{tab:noisestress}), the underlying observation is generated at $\sigma=2.5$ pixels by Gaussian blur followed by two-fold decimation. Independent zero-mean Gaussian noise is then added to each low-resolution band, with standard deviation $qR_b$, where $q\in\{0.01,0.03,0.05\}$ and $R_b=P_{99}(y_b)-P_1(y_b)$ is measured from that band's low-resolution blurred observation. The NumPy random seed is set to 42 before the stress-test loop. The resulting array is clipped at zero before the 20-iteration reconstruction. This clipping removes negative noise excursions and induces a positive background bias; the reported global metrics consequently mix restoration behaviour with the effect of clipping. The noise model is an artificial stress test and is not a calibrated Legacy Survey noise model \citep{dey2019,bertero2009}.

\begin{table}[!htbp]
\centering\small
\caption{Track A noise stress test. Values are sample means across 50 galaxies. Gaussian noise is scaled to each blurred band's $P_{99}-P_1$ range; the observation is clipped to non-negative values.}
\label{tab:noisestress}
\begin{tabular}{llrrr}
\toprule
Noise & Image & PSNR (dB) & Global SSIM & AION cosine \\
\midrule
1\% & Degraded & 27.9067 & 0.8921 & 0.9123 \\
 & RL output & 36.1466 & 0.8628 & 0.8715 \\
3\% & Degraded & 27.4330 & 0.7633 & 0.8505 \\
 & RL output & 31.0500 & 0.6199 & 0.7445 \\
5\% & Degraded & 26.7350 & 0.6257 & 0.8045 \\
 & RL output & 27.7218 & 0.4458 & 0.6814 \\
\bottomrule
\end{tabular}
\end{table}

A separate notebook cell evaluates 5, 10, 20 and 40 RL iterations at the same nominal $\sigma=2.5$ and 3\% noise level, but it generates a new set of noisy observations rather than reusing those used for Table~\ref{tab:noisestress}. Its mean PSNR values are 31.8905, 31.8873, 31.0435 and 29.4132 dB; global SSIM is 0.7258, 0.6844, 0.6199 and 0.5333. The 20-iteration PSNR in this sweep (31.0435 dB) differs slightly from the Table~\ref{tab:noisestress} value (31.0500 dB). Both cells reset NumPy's seed to 42 but consume random draws in different loop orders, so they generate different noisy arrays. The two values are therefore not a same-realization comparison. In the iteration-sweep realization, both global SSIM and AION cosine decline as the iteration count increases. A future controlled comparison should generate one noisy array per galaxy and reuse it across the iteration counts and the noise-stress table. The iteration count is therefore a task-dependent regularisation choice \citep{starck1998,bertero2009}.

\subsection{Scope of representation interpretation}
The Track A results quantify changes in global image metrics and in the ordered flattened AION final-token representation under the combined blur--decimation--interpolation perturbation. Because no spatially registered bar masks are used as evaluation targets in this version, no correlation between AION similarity and bar-region recovery is reported. The AION measurements should be interpreted only as representation sensitivity; they do not provide a validated measure of physical galaxy morphology.

\section{Results: Track B score-prior experiments}
\subsection{VP-SDE-matched synthetic denoising}
I evaluate the score model on the same 64 validation images at each of three VP-SDE corruption levels in Eq.~\eqref{eq:vpsde}. Table~\ref{tab:denoise} gives the recorded sweep means and per-image improvement fractions. At $t=0.02$, $0.05$ and $0.10$, both PSNR and SSIM improve for all 64 images (64/64, or 100\%, at each level). The gains are larger at higher noise levels partly because the inputs start out more degraded. These are matched-corruption denoising results and say nothing about inverting spatial blur. No classical denoiser (including Gaussian smoothing, Wiener filtering or BM3D) was evaluated on the same noise realizations. The results therefore establish improvement over the corrupted input only; they do not establish an advantage over conventional denoising methods. The archived aggregate output contains means and improvement fractions but not the per-image values needed to calculate sample standard deviations; those dispersions are therefore not reported here and must be regenerated from the per-image evaluator before this comparison is treated as a fully uncertainty-characterised result.

\begin{table}[!htbp]
\centering\small
\caption{VP-SDE denoising sweep on 64 validation images. Values are means across images; both PSNR and SSIM improve for all 64 images at each noise level. No classical denoiser baseline is included. Per-image standard deviations are unavailable in the saved aggregate output and are therefore not reported.}
\label{tab:denoise}
\resizebox{\linewidth}{!}{%
\begin{tabular}{rrrrrrrr}
\toprule
$t$ & Input PSNR & Output PSNR & Gain & PSNR improved & Input SSIM & Output SSIM & SSIM improved \\
\midrule
0.02 & 24.1776 & 34.0681 & +9.8904 & 64/64 & 0.5787 & 0.9277 & 64/64 \\
0.05 & 17.9825 & 31.6801 & +13.6976 & 64/64 & 0.2745 & 0.8871 & 64/64 \\
0.10 & 13.2139 & 29.9831 & +16.7692 & 64/64 & 0.1137 & 0.8551 & 64/64 \\
\bottomrule
\end{tabular}}
\end{table}

\begin{figure}[!htbp]
  \centering
  \includegraphics[width=\textwidth, height=0.78\textheight, keepaspectratio]{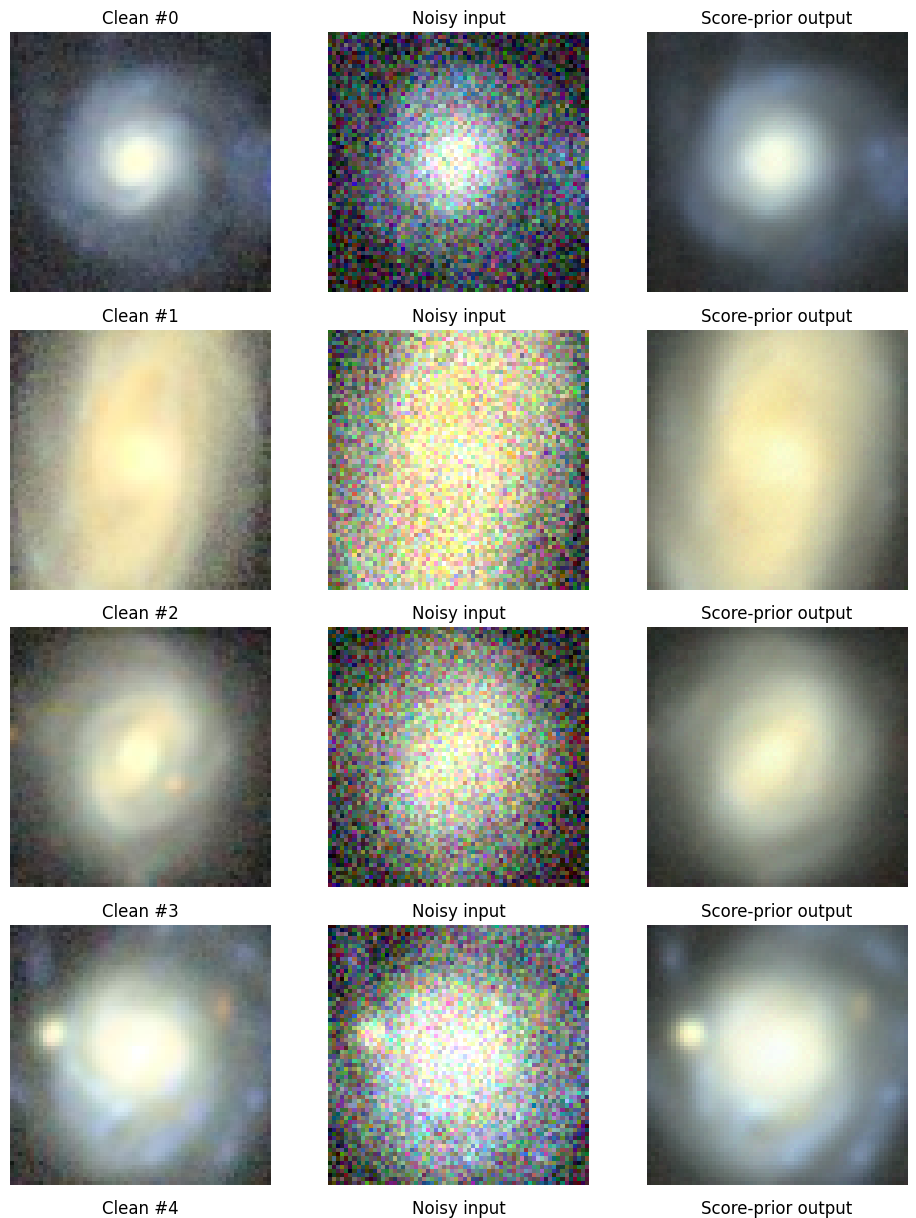}
  \caption{Examples from the VP-SDE-matched denoising experiment: clean validation image, synthetically corrupted input, and score-prior output. The output is visibly smoother in places. This illustrates denoising only; it is not a result of the spatial blur-plus-Poisson-pseudo-count reconstruction.}
  \label{fig:denoising}
\end{figure}

\subsection{Synthetic blur-plus-Poisson-pseudo-count reconstruction}
The first 16 of the 64 images set the Tweedie-style time and the data-consistency step size, giving $t=0.005$, $\eta=3\times10^{-4}$ and three updates. The remaining 48 images played no part in that sweep, but they belong to the validation array used earlier for checkpoint assessment. The test is therefore held out from tuning and is not fully independent.

On the 48 images, the heuristic score-prior pipeline reaches a mean PSNR of 33.9194 dB and SSIM of 0.9047. The observation scores 30.1210 dB and 0.7986, and the selected one-iteration RL baseline scores 30.2390 dB and 0.8012. Paired bootstrap intervals for score-prior minus RL are +3.1396 to +4.2531 dB in PSNR and +0.0893 to +0.1189 in SSIM. These are 95\% percentile intervals from 10,000 paired resamples of the 48 image-level differences, drawn with NumPy \texttt{default\_rng(20261019)}; each bootstrap draw samples 48 image indices with replacement and applies the same sampled indices to both methods. All 48 images improve on both metrics relative to this baseline.

\begin{table}[!htbp]
\centering\small
\caption{Track B synthetic blur-plus-Poisson-pseudo-count benchmark on 48 images held out from the per-image parameter sweep. Values are mean $\pm$ sample standard deviation. The score-prior method uses the heuristic Tweedie initialisation and three approximate data-consistency updates.}
\label{tab:poisson}
\begin{tabular}{lrr}
\toprule
Method & PSNR (dB) & SSIM \\
\midrule
Observation & $30.1210\pm1.0603$ & $0.7986\pm0.0439$ \\
Generalized RL (1 iteration) & $30.2390\pm1.0057$ & $0.8012\pm0.0442$ \\
Score prior + DC updates & $33.9194\pm2.7690$ & $0.9047\pm0.0521$ \\
\bottomrule
\end{tabular}
\end{table}

\begin{figure}[!htbp]
  \centering
  \includegraphics[width=\textwidth, height=\textheight, keepaspectratio]{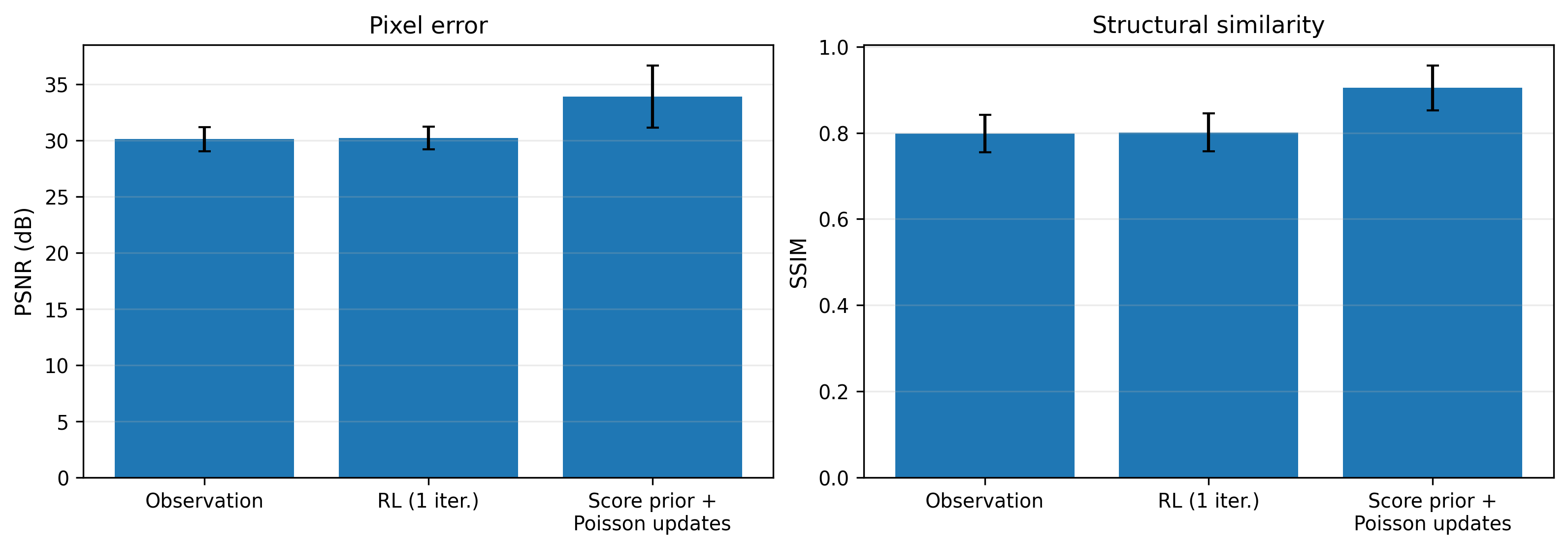}
  \caption{Track B synthetic blur-plus-Poisson-pseudo-count benchmark. Error bars show sample standard deviations across 48 images, not standard errors. The RL baseline was selected by PSNR on only 16 tuning images and uses one iteration.}
  \label{fig:poisson}
\end{figure}

This is not evidence that a score-based method beats classical restoration in general. The RL comparator is weak: on the tuning subset its best PSNR occurs at one iteration, where it barely alters the observation. I did not test damped RL, total-variation-regularized RL, Wiener filtering or other tuned restoration methods. Moreover, Eq.~\eqref{eq:tweedie} treats the blurred Poisson observation as if it were a VP-SDE-corrupted image. I also did not report the score-based initialisation alone on the same 48 images, so the share of the gain due to the initial denoising step, as opposed to the three small data-consistency updates, is unknown. For these reasons the comparison with posterior-based score-prior methods such as those of Feng et al. \citep{feng2023,feng2024} is not a like-for-like one.

\subsection{Full RL iteration-count sweep}
Table~\ref{tab:rlsweep} gives the recorded iteration sweep. PSNR on the first 16 tuning images is highest at one iteration and then declines over the tested range, and the remaining 48 images show a similar trend. The selected baseline is a parameter choice for this evaluation objective. It is not a fair stand-in for the best general-purpose classical deblurring system.

\begin{table}[!htbp]
\centering\small
\caption{Track B generalized RL iteration sweep. Iteration count is selected on the first 16 images using PSNR; the remaining 48 are not used in that selection.}
\label{tab:rlsweep}
\begin{tabular}{rrrrr}
\toprule
Iterations & \shortstack{Tuning\\PSNR} & \shortstack{Tuning\\SSIM} & \shortstack{Evaluation\\PSNR} & \shortstack{Evaluation\\SSIM} \\
\midrule
1 & 30.7129 & 0.8300 & 30.2390 & 0.8012 \\
2 & 30.6238 & 0.8271 & 30.1470 & 0.7985 \\
3 & 30.4986 & 0.8231 & 30.0256 & 0.7947 \\
5 & 30.2303 & 0.8145 & 29.7699 & 0.7864 \\
8 & 29.8418 & 0.8016 & 29.4029 & 0.7737 \\
10 & 29.5997 & 0.7932 & 29.1752 & 0.7655 \\
15 & 29.0516 & 0.7736 & 28.6605 & 0.7463 \\
20 & 28.5717 & 0.7556 & 28.2094 & 0.7287 \\
30 & 27.7607 & 0.7235 & 27.4451 & 0.6975 \\
\bottomrule
\end{tabular}
\end{table}

\begin{figure}[!htbp]
  \centering
  \includegraphics[width=\textwidth, height=\textheight, keepaspectratio]{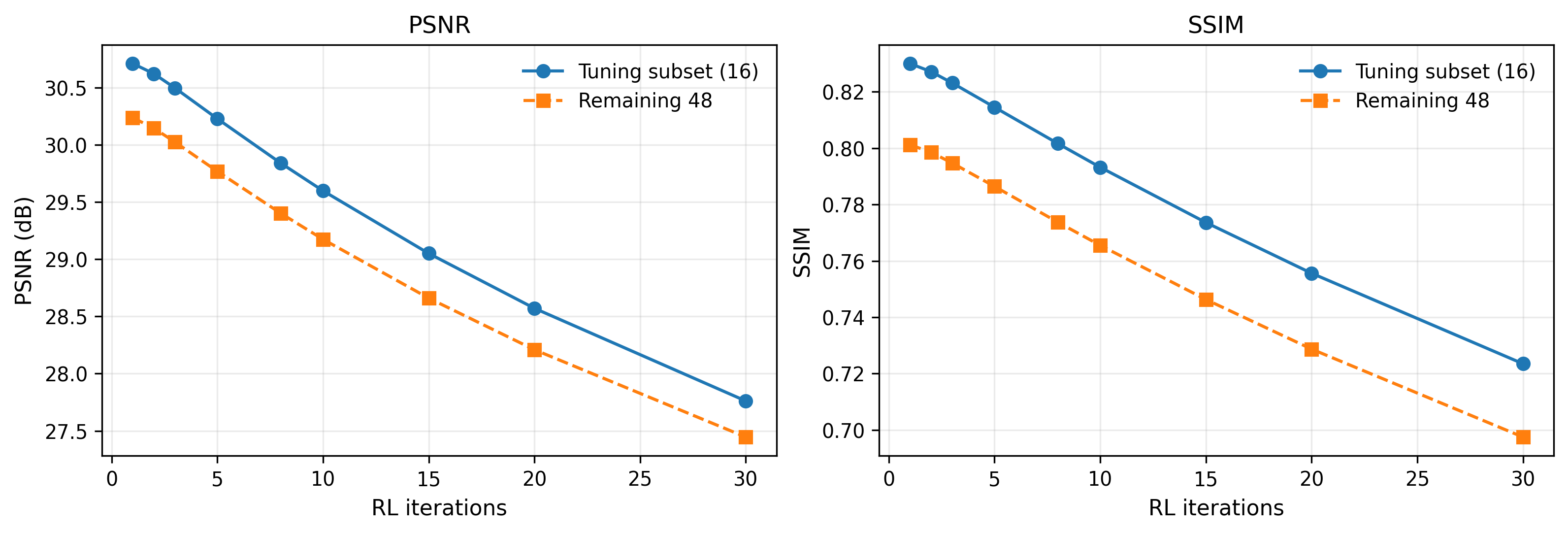}
  \caption{Track B RL iteration sweep. With this implementation both PSNR and SSIM fall as the iteration count grows, one reason a better-conditioned or regularised classical baseline is needed.}
  \label{fig:rl_sweep}
\end{figure}

\subsection{Morphology and fine-detail audit}
The morphology diagnostics (Table~\ref{tab:morph}) tell a more mixed story than the PSNR and SSIM figures. On SSIM and on radial-profile RMSE the score-prior output is the best of the three, and its flux ratio and centroid shift sit very close to the reference, so the large-scale light distribution is being preserved. The gradient-RMS ratio and the high-frequency RMS ratio, on the other hand, are markedly lower for the score-prior output (0.79 and 0.60) than for either the raw observation or the RL output, which is consistent with suppression of small-scale structure. This is why the PSNR and SSIM gains are not interpreted alone as evidence of morphology preservation.

\begin{table}[!htbp]
\centering\small
\caption{Track B morphology audit, averaged over the 48 evaluation images. The table reports signed means for ratio-valued diagnostics; these means can conceal object-to-object deviations from unity. Mean absolute deviations $N^{-1}\sum_i|r_i-1|$ are not included because they are not present in the saved notebook summaries. All quantities are image-level proxies, not calibrated measurements of physical bars.}
\label{tab:morph}
\begin{tabularx}{\linewidth}{>{\raggedright\arraybackslash}p{0.34\linewidth}rr>{\centering\arraybackslash}X}
\toprule
Diagnostic & Observation & RL (1 iter.) & \shortstack{Score prior +\\Poisson DC} \\
\midrule
Flux ratio & 0.999087 & 0.998845 & 0.998533 \\
Centroid shift (pixel) & 0.009495 & 0.009429 & 0.009285 \\
Ellipticity absolute error & 0.000967 & 0.000277 & 0.000335 \\
Gradient-RMS ratio & 0.876923 & 0.912123 & 0.792865 \\
High-frequency RMS ratio & 0.848177 & 0.897561 & 0.604716 \\
SSIM to target & 0.798635 & 0.801199 & 0.904683 \\
Radial-profile RMSE & 0.006752 & 0.004800 & 0.003453 \\
\bottomrule
\end{tabularx}
\end{table}

\begin{figure}[!htbp]
  \centering
  \includegraphics[width=\textwidth, height=\textheight, keepaspectratio]{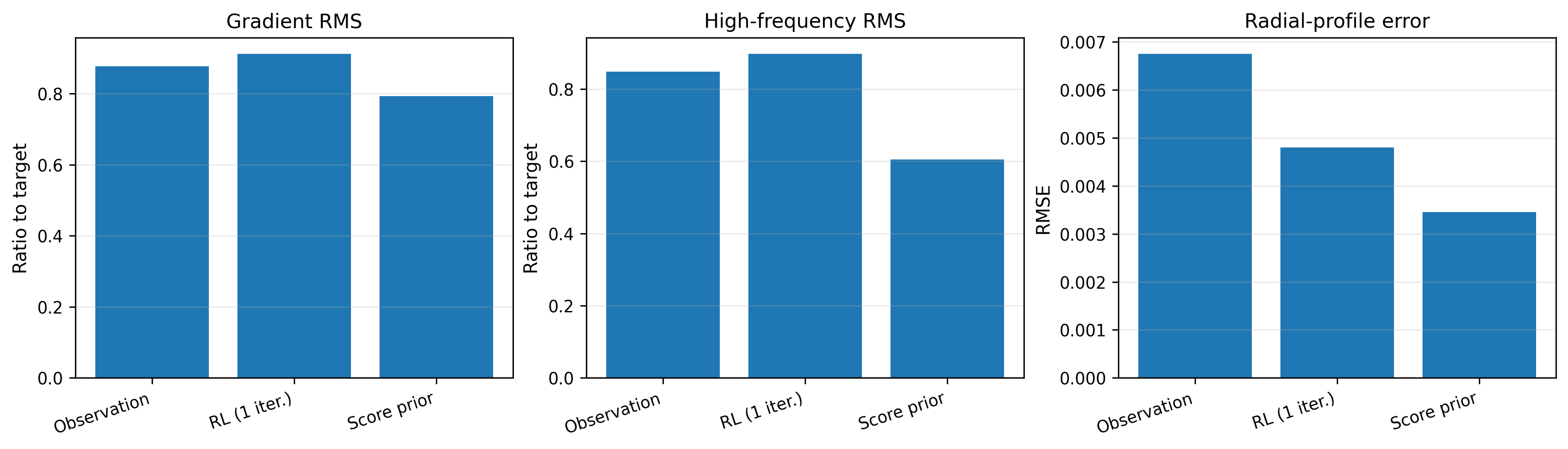}
  \caption{A selection of the Track B morphology diagnostics from Table~\ref{tab:morph}. The score-prior output wins on SSIM and radial-profile error but loses on the gradient and high-frequency ratios, i.e. it has given up fine-scale detail.}
  \label{fig:morphology}
\end{figure}

\section{Discussion}
The two tracks provide complementary but separate numerical diagnostics. In Track A, the frozen AION-1 representation changes systematically under the combined blur, two-fold decimation and linear-interpolation perturbation: cosine similarity decreases as the perturbation becomes stronger, while the Euclidean distance between ordered flattened token tensors increases. When the generalized Richardson--Lucy reconstruction is supplied with the matched synthetic operator, global PSNR and SSIM improve relative to the degraded input. These findings demonstrate sensitivity of the selected image representation and numerical consistency of the matched synthetic reconstruction. They do not establish performance on real telescope observations, where the PSF, noise, calibration and sampling process are more complicated. In particular, no bar-region measurements are reported because the available segmentation arrays were not verified as WCS-registered evaluation masks.

Track B shows that the trained score model improves PSNR and SSIM relative to its VP-SDE-corrupted inputs for all 64 evaluated validation images. Because no classical denoiser was tested on the same noise realizations, this experiment does not show that the score model outperforms conventional denoising methods. The blur-plus-Poisson-pseudo-count experiment is a separate heuristic test. Its initialization was derived for Gaussian VP-SDE corruption and does not incorporate the spatial forward operator, and only three approximate likelihood-gradient updates follow it. The present runs therefore do not establish whether the score prior recovers structure removed by blur or mainly suppresses noise in a way that raises the reference-based metrics. The RGB inputs are rendered 8-bit code values rather than calibrated linear flux, so the Poisson pseudo-count model is a controlled synthetic perturbation rather than a physical model of astronomical photon statistics.

The experiments also illustrate why no single image metric is sufficient. The score-prior pipeline improves PSNR and SSIM in the synthetic blur-plus-pseudo-count experiment, while the high-frequency RMS ratio is substantially lower than for the observation and the one-iteration RL output. This is consistent with attenuation of fine-scale structure. In the Track A noisy stress test, PSNR can improve while global SSIM and AION cosine decrease, showing that pixel error, structural similarity and representation sensitivity need not move together. The results therefore support reporting multiple diagnostics and inspecting the type of structure each metric measures; they do not identify which physical galaxy features are preserved.

AION-1 cosine similarity should not be used as a shortcut for morphology validation on the present evidence. The reported quantity is computed from the coordinate-wise flattened final-token tensor, is sensitive to token ordering, and has not been compared with mean-pooled or architecture-defined global representations. No spatially registered morphology labels were used to calibrate it. It is therefore interpreted only as a measure of sensitivity of the selected AION representation to the synthetic image perturbations.

Finally, the score prior was trained on 2,369 images at $64\times64$ resolution, which is an engineering-scale dataset rather than a representative sample of the galaxy population. A limited terminal-prior diagnostic was conducted, but it used an approximate terminal distribution and is not a comprehensive unconditional-generation evaluation. Generation quality and reconstruction quality should be assessed separately, and a future public release should pin down the exact checkpoint, evaluation code and per-image outputs needed to repeat the reported numbers.

\section{Limitations and validation plan}
The experiments are exploratory and have several limitations that restrict their interpretation.

For Track A, the principal forward-model limitation is the combination of Gaussian blur, two-fold decimation and subsequent linear interpolation. Because no decimation-and-interpolation-only control was run, the observed trends cannot be attributed to Gaussian width alone. The blur-and-decimation adjoint was checked by a dot-product test, with relative discrepancy below $4.41\times10^{-7}$; this verifies the implemented discrete operator pair but not the realism of the assumed telescope model. The 50 objects were selected from a pool filtered using \GZ{} bar votes and positive pixels in a distributed segmentation channel. The scale provenance and WCS alignment of those segmentation arrays could not be verified, and the original notebook applied a further pixel-scale conversion to arrays documented as already resampled. Accordingly, all mask-derived regional results and correlations have been excluded from this version. The sample-selection procedure remains tied to that prefiltered candidate pool and is not representative of all galaxies. Track A summary outputs do not retain standard deviations for every metric. The noise stress tests also clip negative values, which biases the faint background upward, and their noise amplitude is defined relative to a per-band percentile range rather than to a calibrated survey noise model. The mild degradation level was included in the sensitivity experiment, but the notebook did not report a corresponding RL reconstruction; no technical exclusion criterion was recorded.

For Track B, the 48 reconstruction-evaluation images and the 64 denoising images are subsets of the validation array used to monitor training and choose the checkpoint; they are not independent of model development, and no untouched test split was used. The RGB inputs are 8-bit rendered values rather than calibrated linear flux. The $s=1000$ Poisson experiment is consequently a synthetic pseudo-count perturbation, not a physical photon-counting simulation. The VP-SDE denoising experiment has no classical Gaussian, Wiener or BM3D comparator, and per-image dispersions for Table~\ref{tab:denoise} were not retained. Thus the reported denoising gains are comparisons with the corrupted inputs only. The RL comparator in the blur-plus-pseudo-count experiment is weak: one iteration gives the best tuning PSNR in the tested sweep, and no damped or TV-regularized RL, Wiener deconvolution or other tuned deblurring baseline was evaluated. The Tweedie initialization is applied to a blurred pseudo-count observation for which it was not derived, its contribution has not been separated from that of the three data-consistency updates, and the effective step is coupled to the pseudo-count scale through $\eta_{\mathrm{eff}}=s\eta$. The morphology audit reports image-level proxies; the reduced high-frequency ratio for the score-prior output remains a sign of fine-detail attenuation. These proxies are not calibrated measurements of physical bars. The AION representation comparison uses a flattened ordered token tensor and has not been checked against a mean-pooled representation. The Table~\ref{tab:noisestress} and Track A iteration sweep use different noise realizations, so their 20-iteration rows are not a common-input comparison.

A subsequent study should verify the scale and provenance of the original GZ3D segmentation products, reproject the original masks through the WCS, and audit the registrations before undertaking any bar-region evaluation. It should add decimation-only and blur-only controls, report the omitted mild-level RL reconstruction, compare flattened and pooled AION representations, and evaluate the score model on an untouched RGB test split. It should also retain per-image metrics, report uncertainty and dispersion, use common noise realizations across iteration sweeps, compare against properly tuned classical denoisers and deblurring methods, isolate the score initialization from data-consistency updates, and test more realistic PSFs and noise models. A forward-model-aware score-based posterior method and validation on real observations are further steps toward scientifically meaningful astronomical reconstruction. The present experiments do not establish validated recovery of physical galaxy morphology.

\section{Conclusion}
Track A shows that a frozen AION-1 final-token representation responds systematically to a combined Gaussian-blur, decimation and interpolation perturbation, and that generalized Richardson--Lucy iterations supplied with the matched synthetic operator improve global PSNR and SSIM. These results establish representation sensitivity and numerical behaviour for the defined synthetic problem, not performance on real astronomical observations. Mask-derived bar-region measurements have been excluded because the segmentation scale and WCS registration could not be verified.

Track B shows that an NCSN++ score model improves reference-based PSNR and SSIM under its matched VP-SDE corruption for the evaluated validation images. A separate heuristic score-prior pipeline also improves the reported metrics over a one-iteration RL baseline in a synthetic blur-plus-Poisson-pseudo-count experiment. The latter comparison is limited by rendered 8-bit inputs, a heuristic initialization that does not match the actual corruption, reuse of the development validation array, a weak classical baseline and evidence of high-frequency attenuation. No superiority over established denoising or deblurring methods is claimed. The contribution of this version is a transparent account of these controlled experiments and their limitations; independent evaluation, verified morphology labels, more realistic observation models and stronger baselines are required before drawing conclusions about physical galaxy-structure recovery.

\section*{Data and code availability}
The analysis notebook and associated code are available in the project repository at \url{https://github.com/rajit17/AION_Galaxy_Inverse_Imaging}. The current release does not include the step-5,000 model checkpoint, all per-image intermediate arrays, or the original Track A FITS cutouts. Reproducing every reported result may therefore require regenerating intermediate outputs and obtaining the original data products from their respective providers. Correspondence: \href{mailto:rajit.17shri1@gmail.com}{rajit.17shri1@gmail.com}. The Legacy Survey and \GZ{} products remain subject to their original data-access terms \citep{dey2019,masters2021}.

\section*{Funding}
This work received no external funding.

\section*{Declaration of competing interest}
The author declares no competing financial interests or personal relationships that could have influenced the work reported in this paper.

\section*{Acknowledgements}
The author thanks the developers of AION-1, the DESI Legacy Imaging Surveys, Galaxy Zoo: 3D, and the open-source score-prior implementation that served as the starting point for Track B.

\section*{Declaration of generative AI and AI-assisted technologies in the manuscript preparation process}
ChatGPT (OpenAI) was used to assist with code generation and debugging and to support the organisation and language editing of this manuscript.

\footnotesize
\setlength{\bibsep}{1pt}

\end{document}